# Design of Hybrid Wind Turbine with Embedded Mechanical Storage providing Dispatch Capability

Rui Li[1,†], Qinran Hu[2,3,†], Jie Cheng[4,†], Xinyu Chen[2,5*†], Shengwei Mei[1*†], Jiajun Lyv[6†], Michael McElroy[2*†]

1. School of Electrical Engineering, Tsinghua University, Beijing China, 10086
2. Join A. Paulson School of Engineering and Applied Sciences, Harvard University, Cambridge, USA, 02138
3. School of Electrical Engineering, Southeast University, Nanjing, China, 210096
4. Department of Electrical Engineering, University of Nebraska-Lincoln, Lincoln, NE,USA, 68588
5. School of Electrical Engineering, Huazhong University of Science and Technology, Wuhan, China, 430074
6. School of Electrical Engineering, Xi'an Jiaotong University, Xi'an, Shaanxi, China, 710049

[*]Correspondence to xchen@seas.harvard.edu (X.C.), mbm@seas.harvard.edu (M.B. M.), meishengwei@tsinghua.edu.cn (S.M.);

[†] These authors contributed equally to this work.

**[Summary]**

**Wind power is one of the lowest cost, fastest growing options to reduce $CO_2$ emissions globally. Variability is the major barrier for its comprehensive replacement of fossil alternatives. Despite intensive efforts, battery storage remains expensive as a means to mitigate the variability. Here, we propose a novel hybrid wind turbine design with several mechanical transmission and mechanical storage add-ons. The modified system is capable of capturing kinetic energy otherwise wasted at high wind speed, releasing it at lower wind speed. It provides for higher efficiency, enabling in addition critical dispatch capabilities missing with conventional systems. Tested based on real-world data, we show that the reconfigured design can increase energy yields by ~20% for wind-rich areas in both the US and China, enhance revenue by 25%-100% for different US power markets, while realizing a 63% reduction in capacity required to accomodate a specific $CO_2$ reduction target for wind-rich regions in China.**

**[Introduction]**

As defined in the Paris Agreement, capping average global surface temperature at 2°C or preferably 1.5°C will require elimination of effectively all anthropogenic sources of $CO_2$ within the next few decades (*1*). Wind power is regarded as perhaps the most important renewable source of electricity. The global cumulative installed capacity of wind power increased by 3400% from 2000 to 2018 (*2*). The levelized cost of electricity from wind power declined to $0.06/kWh in 2018 (*3*), competitive with coal- and gas-fired generators, representing one of the lowest cost renewable sources. The inherent variability and uncertainty associated with wind power, however, poses a significant challenge for further replacement of fossil generators (*4*,*5*). Conventional wisdom for mitigating the variability of wind power suggests installation in power grids of energy storage systems, such as batteries (*6*), supercapacitors (*7*), compressed air systems (*8*), pumped hydro (*9*), and flywheels (*10*). These technologies may be restricted to specific geographic locations and are likely to incur significant additional costs (*11*). Here we propose a novel design for a hybrid wind turbine, with addition of several mechanical transmission and mechanical storage components. Tested based on actual wind conditions and real power system/market conditions in both the US and China, this system can reduce the fluctuations of power output from conventional turbines, improving the overall electricity yield, while enhancing system flexibility and increasing revenue in power markets with relatively minor addition of costs. The new wind turbine design offers a promising cost-effective approach for rapid de-carbonization of energy systems globally.

## [Results]

A typical wind turbine includes two major components, the rotor (including blades, shafts, hub) and the generator (including gearbox, generator, DC/AC conversion components) (illustrated in Fig. 1C). The power output varies non-linearly with wind speed according to the power curve (*12*), as depicted in Fig.1A. When wind speeds are lower than the rated speed (about 14m/s) of the turbine, power output is proportional to the cube of the wind speed, and the generator operates at a status lower than its maximum capacity, with part of the generator’s potential capacity idled. When the wind speed is higher than the rated speed of the turbine, the generator reaches its capacity limit (rated capacity) and pitch control is activated to reduce the fraction of energy captured by the blades, resulting in under-utilization of available wind kinetic energy. To resolve this dilemma, we propose a hybrid design capable of storing kinetic energy otherwise wasted at higher wind speeds, reusing this source at lower wind speeds taking advantage of generator capacity that would be idled otherwise. The hybrid design incorporates in the traditional wind turbine a parallel mechanical transmission and mechanical storage system. With this design, the electricity output from the wind turbine is effectively decoupled from the variation of wind speeds, providing a relatively constant output of power independent of variations in wind speeds (Fig.1B). Further, the efficiency of the hybrid wind turbine design is higher than the efficiency of traditional turbines, capturing as it does otherwise wasted kinetic energy in the range of higher wind speeds.

The detailed structure of the novel hybrid wind turbine is illustrated in Fig.1D. Compared to a traditional wind turbine, a mechanical add-on is introduced to reform the connection between the mechanical gear transmission and the electrical generator as highlighted by the dashed box in Fig.1D. The additional components are connected mechanically to avoid the cost of the unnecessary motors and generators commonly incorporated in other storage systems (*8, 13*). The mechanical add-ons include four key components, a continuously variable transmission (CVT), a variable displacement machine (VDM), a thermal energy storage (TES) system, and an on- or under-ground air storage tank (similar to existing compressed air storage tanks). The VDM represents a reversible compression/expansion machine (fig. S1), which can work either in a compression cycle to store wind mechanical energy (at high wind speeds) or in an expansion cycle to compensate for the wind energy deficit at low wind speeds. The CVT is deployed to adjust the rotating speed of the VDM to guarantee the high-efficiency operation of the VDM (fig. S2), such that the efficiency can reach 75~85% in a single compression or expansion operation. The TES, composed of a cheap packed bed of rocks, reduces the temperature of the high-pressure air developed in the compression cycle of the VDM before injecting this air to the storage tank, allowing for reheating of high-pressure air in the expansion cycle. The detailed descriptions of the mechanical add-ons, the internal forces and an analysis of energy flows, as well as control algorithms are presented in the supplementary information.

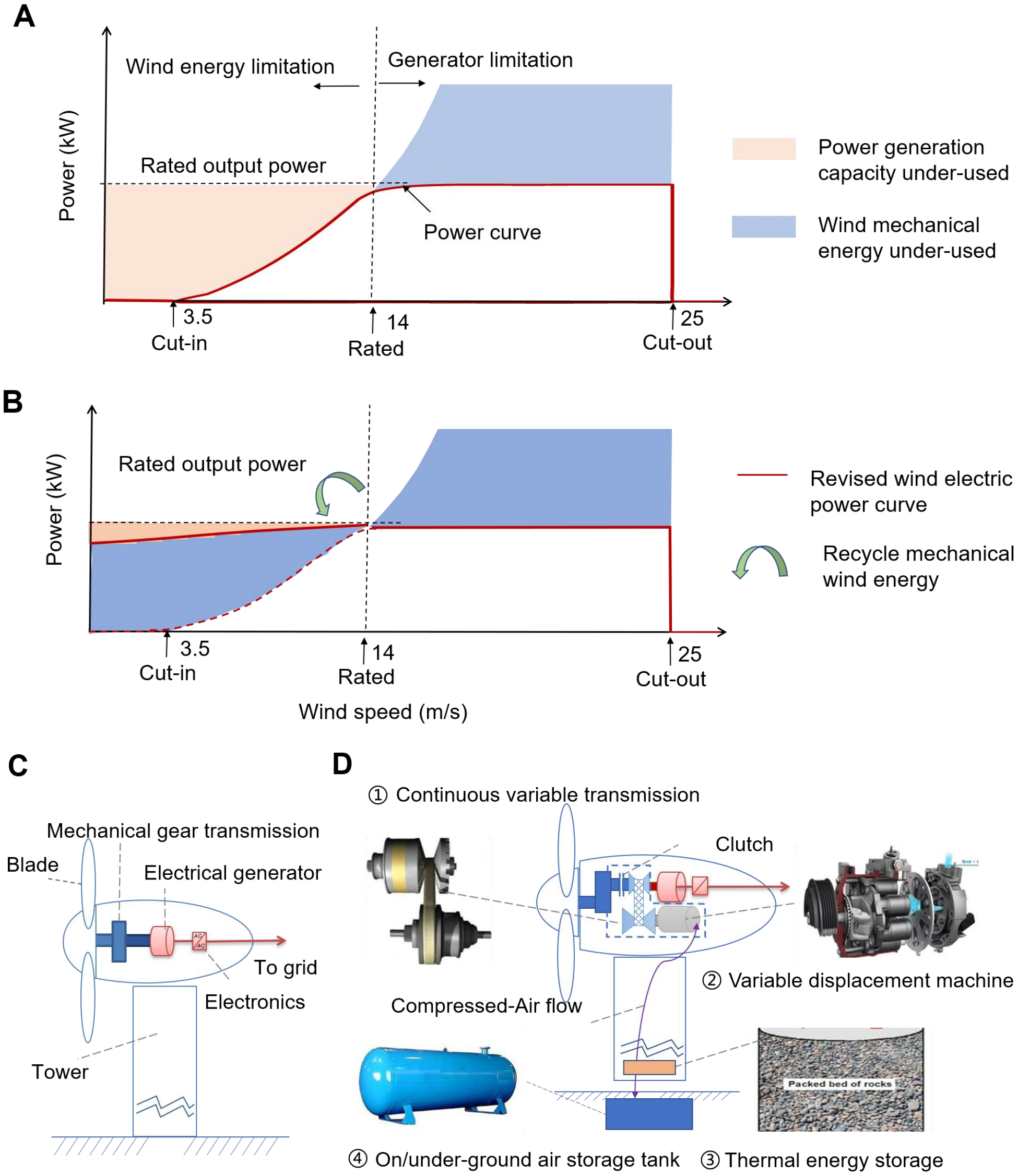

**Fig.1. Fundamental operational principles and structural design for the novel hybrid wind turbine with embedded air powered mechanical storage. (A)** The power curve for a traditional wind turbine, idled generator capacity at lower wind speed and under-utilized kinetic energy at higher speed. **(B)** The power curve of the proposed hybrid wind turbine, which allows for a relatively constant power output by recycling the under-utilized kinetic energy at high wind speeds to lower wind speed conditions. **(C)** The major mechanical and electrical components for a conventional wind turbine. **(D)** Illustrative diagram for a hybrid wind turbine with mechanical transmission and storage add-ons (indicated within dashed blue box).

The proposed new wind turbine design, as noted earlier, can increase the total yield of electricity as a consequence of the additional kinetic energy captured at higher wind speed. To validate the effectiveness of this turbine under real wind speed conditions, we simulated the operation of the hybrid wind turbine at an hourly resolution throughout an entire year over 5000 geographical locations in both China and United States - the two largest national emitters of $CO_2$. Hourly wind speeds were derived from an assimilated meteorological database (MERRA-2, *14*) with geographical resolution of 0.5° by 0.65°. For illustrative proposes, we consider new designs reflecting modifications of the conventional 1.5MW Gold Wind and 2.5MW General Electric wind turbines installed commonly in the China and US respectively. The detailed mechanical structures and operational mechanisms for the new designs are summarized in the supplementary information (table S1, table S2, and Methods and Materials). The analyses indicate that the hybrid wind turbine can improve the power generation yield (indicated as the capacity factor in Fig. 2) by ~20% in wind-rich regions of both the US and China (central plain in the US and Northern China), compared with the performance of traditional turbines of the same size and conventional configuration. Sensitivity analyses regarding blade radius, VDM power capacity, and storage capacity are presented in the supplementary information. Detailed parameters could be optimized with respect to different wind conditions to further improve performance. With an increment of 5% and 10% in blade lengths of the hybrid turbine, capacity factors could be increased by 20%~37% (fig. S5).

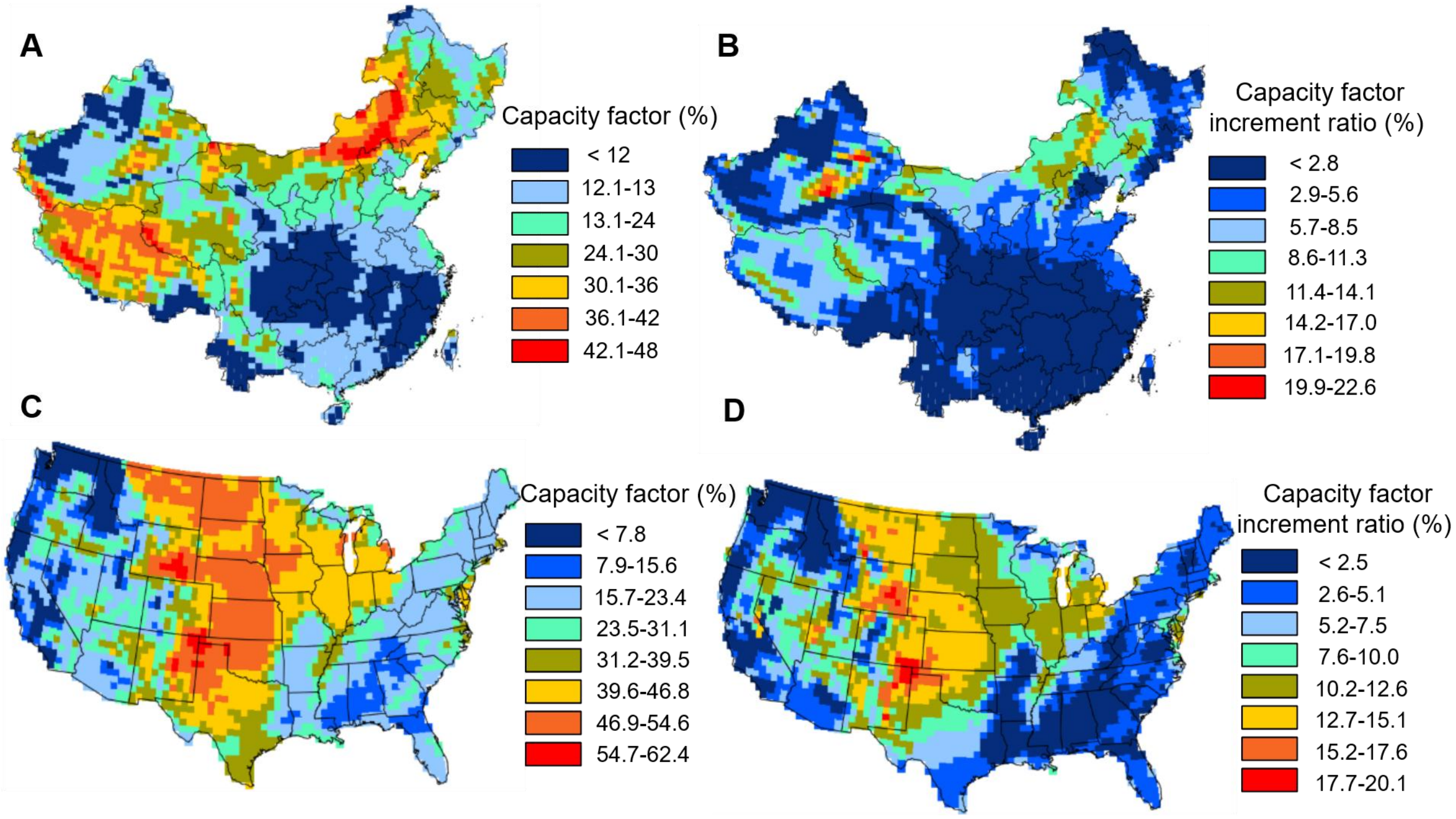

**Fig.2. Electricity generation improvement with 1.5 MW hybrid WT in China and 2.5 MW hybrid in the United States less Hawaii and Alaska.** (A) Map of the capacity factors for deployment in China of 1.5 MW hybrid WTs with 2 MW VDM and 24 h storage capacity. (B) Map of the improvement of the capacity factors with the conditions envisaged in (A) with respect to deployment of conventional 1.5 MW systems. (C) Map of capacity factors associated with deployment over the continental US of 2.5 MW hybrid WTs with 2 MW VDM and 24 h storage capacity. (D) Map of the improvement of the capacity factors realized for the conditions envisaged in (C) with respect to results expected from deployment of conventional 2.5 MW turbines.

The hybrid turbine can not only effectively increase energy yield, but can also significantly improve revenue for wind producers in US electricity markets. The revenue for wind power in power markets depends on both the electricity generation and the wholesale market price. The wholesale price varies markedly over different times of the day. At night when the wind is strong and power demand is low, the wholesale price of electricity can decline to zero or even become negative (*15*). Revenue for wind producers is limited over these time periods. The new design, on the other hand, allows for adjustment of electricity output in response to price fluctuations, since the power output and wind speed are largely decoupled. To quantify the benefits of the new wind turbine in actual US power markets, we simulated its operation with real wind speeds and actual wholesale market pricing data for all six major US electricity markets. An optimization model for scheduling the hybrid system under market conditions is summarized in Materials and Methods. The results indicate that improvements in revenue are significant for all power markets: NYISO by 32%~39.12%, MISO by 16.96%~26.19%, ISO-NE by 28.5%~35.95%, ERCOT by 26.26%~50.21%, and PJM by 24.38%~33.23% (Fig.3 A-E). The new design can increase revenue by as much as 50.40%~129.60% in the California ISO (Fig.3 F), a market with particularly volatile prices in conjunction with the higher penetration of renewables *(16)*. Note that this estimate for the increase in revenue is relatively conservative since additional revenue streams could be derived from the capacity and ancillary service markets (*17-19*).

The incremental costs associated with the hybrid design involve mainly expenses for VDM (5%~6%), CVT (2%~4%), thermal storage (1%), and air storage (1%), totaling about 9%-12% compared with the cost for traditional wind turbines of the same size and configuration (see detailed cost breakdown in supplementary information). The increase in revenue thus outweighs significantly the incremental cost for the reconfigured wind turbine, underscoring its economic advantage.

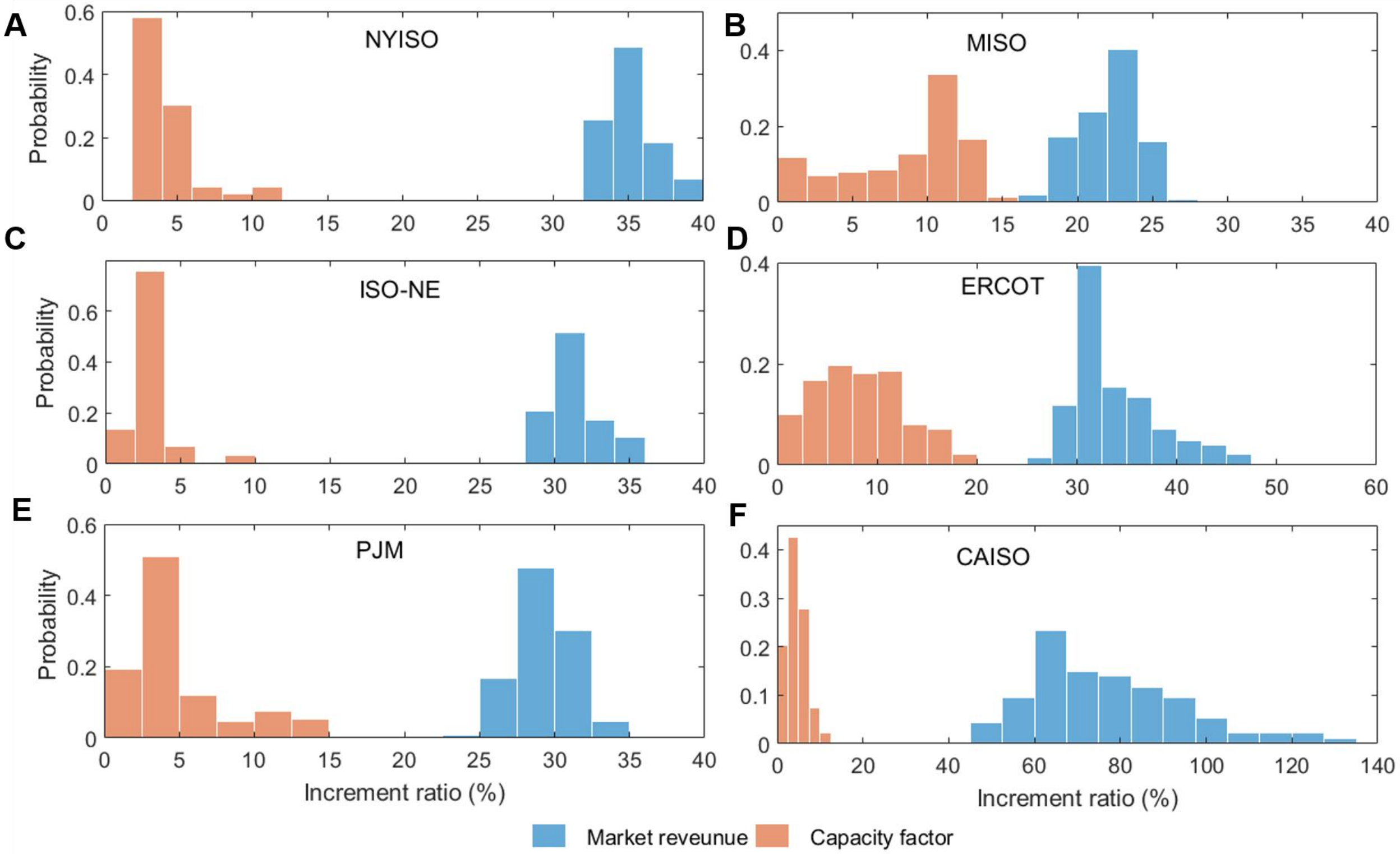

**Fig. 3. Improvements of capacity factor and wholesale revenue for the proposed wind turbine compared with traditional wind turbines in all major US power markets.** Capacity factor and wholesale revenues for both traditional wind turbine and proposed hybrid wind turbine are compared in 1189 sample locations within major power markets. The improvements in revenue and capacity factors for the hybrid wind turbine are illustrated for **(A)** New York Independent System Operator (NYISO), **(B)** Midcontinent Independent System Operator (MISO), **(C)** ISO New England (ISO-NE), **(D)** Electric Reliability Council of Texas (ERCOT), **(E)** Pennsylvania-New Jersey-Maryland Interconnection (PJM) and **(F)** California Independent System Operator (CAISO) respectively.

Incorporating variable wind power into inflexible power systems has been the primary challenge in achieving a higher level of penetration for renewables in China. Coal-fired generators and combined heat and power units account for 37% and 43% of the generation mix for wind-rich northern China *(20,21)*. These generation units are unable however to keep up with the variation of wind power. As a result, a significant fraction of potentially available power generation from wind is curtailed. The cumulative financial loss due to the curtailment of wind power over the past five years amounted to 10 billion USD (*22*). The hybrid system proposed here would significantly mitigate the curtailment issue, as it would result not only in less variable power output but could provide also for dispatch capability while offering a source of reserve power.

To test the effectiveness of the new turbine design, a unit commitment model was developed incorporating all characteristics of the new turbine with full considerations of power system operational requirements (see detailed modeling in Supplementary Information). Based on actual data (see Supplementary Material) for the Western Inner Mongolia power system (a provincial region with the largest wind installation in China), hourly simulations of power system operation were conducted for an entire year under different wind penetrations. The operational results for both the proposed hybrid systems and conventional turbines are illustrated in Fig. 4. Assuming 40GW of installed wind capacity, hourly power balances for a two-week time interval are illustrated in Fig. 4A. For the conventional wind turbine scenario, wind power needs to be curtailed at high wind conditions while coal-fired units have to ramp up production during less windy days. In contrast, the proposed hybrid wind turbine would allow for a relatively constant source of power over this two-week period, substituting for almost all the of electricity generated by conventional thermal units. At this wind level, overall wind power production increased by 29% for the entire year, as shown in Fig.4B. Assuming a carbon reduction target of 20% for the studied system, it would require installation of 62 GW of conventional wind turbines, but would need only 23 GW of hybrid wind turbines (Fig.4D). The required capacity (and the total cost) is significantly reduced as curtailment is largely mitigated at higher wind penetration with the new turbines (Fig.4C). This indicates that the proposed hybrid wind turbine could be effective in the Chinese situation not only to improve system flexibility but also to reduce curtailment.

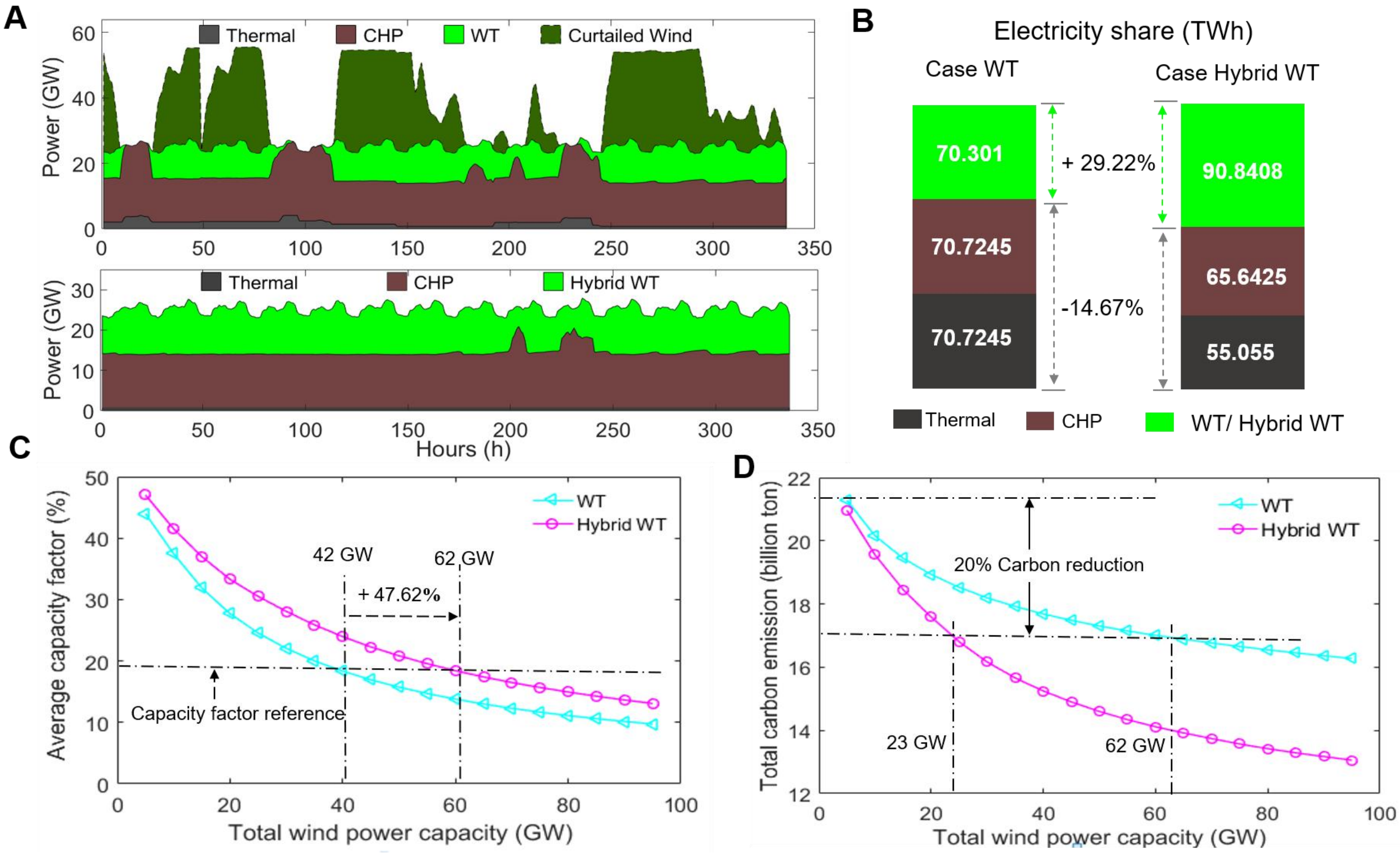

**Fig. 4. Power system production simulations with hybrid wind turbines in West Inner Mongolia Grid, China.** **(A)** Comparison of power production and energy balance over a typical two week interval for 40 GW WT vs. 40GW hybrid WT. Hybrid WT maintains an uninterrupted electricity output and almost eliminates the need for electricity from traditional thermal power plants. **(B)** Redistribution of electricity share among different sources using 40 GW WT vs. 40GW Hybrid WT. Hybrid WT offers a 29.22% increment of wind electricity eliminating need for 14.67% of fossil fuel-based electricity. **(C)** Comparison of an improved wind power capacity penetration curve provided by the Hybrid WT. The capacity factor reference line is set at 19.14% per average wind CF in 2017. Hybrid WT can increase wind power capacity from 42 GW to 62 GW, a 47.62% increment, under the same thermal unit regulation capacity. **(D)** Comparison of total $CO_2$ emission reductions for different wind power capacities using Hybrid WT vs. WT; 23 GW of hybrid WT or 62 GW of conventional WT needed to realize a 20% reduction of carbon emissions.

## [Discussion]

Overall, we proposed a novel design for a hybrid wind turbine. With several mechanical transmission and mechanical storage add-ons, this system is capable of capturing and storing kinetic energy otherwise wasted at high wind speeds utilizing it at lower wind speeds. The design improves the overall efficiency by capturing additional kinetic energy. More importantly, the reconfigured design enables dispatch capability for the new turbines, contributing potentially to a significant increase in revenue in US power markets and a decrease in curtailment for inflexible Chinese power systems. The incremental cost for the hybrid turbine is lower than the cost for alternative stand-alone electrical storage systems, avoiding costs for motor/generator and AC/DC conversion components, a significant fraction of the expense for conventional storage systems. The results indicate that cost-effectiveness for the revised design is fully justified for both the US and China. Conventional wind power has evolved already as the most cost-competitive non-hydro renewable source of electricity. By further improving the efficiency and enabling dispatch capability, the system proposed here could play an important role in the decarbonization of future global energy systems.

## References and Notes

1. Cheung, W, Reygondeau, G., and Frölicher, T.L. (2016). Large benefits to marine fisheries of meeting the 1.5 C global warming target. Science *354*,1591-1594.
2. IRENA, “Renewable capacity statistics 2019”, (International Renewable Energy Agency, 2019).
3. IRENA, “Renewable power generation costs in 2017”, (International Renewable Energy Agency, 2018).
4. Albadi, M.H., and El-Saadany, E.F. (2010). Overview of wind power intermittency impacts on power systems. Electric Power Systems Research *80*, 627-632.

5. Lu, X.,. McElroy, M.B., Peng, W., Liu, S., Nielsen, C.P., and Wang, H. (2016). Challenges faced by China compared with the us in developing wind power. Nature Energy *1*, 1-7.

6. Dunn, B., Kamath, H., and Tarascon, J.M. (2011). Electrical energy storage for the grid: a battery of choices. Science. *334*, 928-935.

7. Abbey, C., and Joos, G. (2007). Supercapacitor energy storage for wind energy applications. IEEE Transactions on Industry Applications *43*, 769-776.

8. Swider, D.J. (2007). Compressed air energy storage in an electricity system with significant wind power generation. IEEE Transactions on Energy Conversion *22*, 95-102.

9. Ding, H., Hu, Z., and Song, Y. (2012). Stochastic optimization of the daily operation of wind farm and pumped-hydro-storage plant. Renewable Energy *48*, 571-578.

10. Díaz-González, F., Sumper, A., Gomis-Bellmunt, O., and Bianchi, F.D. (2013). Energy management of flywheel-based energy storage device for wind power smoothing. Applied Energy *110*, 207-219.

11. Chen, H., Cong, T.N., Yang, W., Tan, C., Li, Y., and Ding, Y. (2009). Progress in electrical energy storage system: A critical review. Progress in Natural Science *19*, 291-312.

12. Muljadi, E., and Butterfield, C.P. (2001). Pitch-controlled variable-speed wind turbine generation. IEEE Transactions on Industry Applications *37*, 240-246.

13. Budt, M., Wolf, D., Span, R., and Yan, J. (2016). A review on compressed air energy storage: Basic principles, past milestones and recent developments. Applied Energy *170*, 250-268.

14. Rienecker, M. M., Suarez, M. J., Gelaro, R., Todling, R., Bacmeister, J., Liu, E., Bosilovich, M. G., Schubert, S.D., Takacs, L., Kim, G. K., and Bloom, S. (2011). MERRA: NASA’s modern-era retrospective analysis for research and applications. Journal of Climate *24*, 3624-3648.

15. Nicolosi, M. (2010). Wind power integration and power system flexibility–An empirical analysis of extreme events in Germany under the new negative price regime. Energy Policy *38*, 7257-7268.

16. Makarov, Y.V., Loutan, C., Ma, J., and De Mello, P. (2009). Operational impacts of wind generation on California power systems. IEEE Transactions on Power Systems *24*,1039–1050.

17. Drury, E., Denholm, P., and Sioshansi, R. (2011). The value of compressed air energy storage in energy

and reserve markets. Energy *36*, 4959–4973.

18. Nock, D.. Krishnan, V., and McCalley, J. D. (2014). Dispatching intermittent wind resources for ancillary services via wind control and its impact on power system economics. Renewable Energy *71*, 396-400.

19. Ullah, N.R., Bhattacharya, K., and Thiringer, T. (2009). Wind farms as reactive power ancillary service providers—technical and economic issues. IEEE Transactions on Energy Conversion *24*, 661-672.

20. Kang, C., Chen, X., Xu, Q., Ren, D., Huang, Y., Xia, Q., Wang, W., Jiang, C., Liang, J., Xin, J., and Chen, X. (2013). Balance of power: toward a more environmentally friendly, efficient, and effective integration of energy systems in China. IEEE Power and Energy Magazine *11*, 56-64.

21. Chen, X., McElroy, M.B., Wu, Q., Shu, Y., and Xue. Y. (2019). Transition towards higher penetration of renewables: an overview of interlinked technical, environmental and socio-economic challenges. Journal of Modern Power Systems and Clean Energy *7*, 1-8.

22. Qi, Y., Dong, W., Dong, C., and Huang, C. (2019). Understanding institutional barriers for wind curtailment in China. Renewable and Sustainable Energy Reviews *105*, 476-486.

## Acknowledgments

**Funding:** We acknowledge the support from the Harvard Global Institute, National Natural Science Foundation of China (51621065, U1766203, 51807101), Harvard Climate Change Solutions Fund (2018), and the US National Natural Science Foundation (NSF) CAREER (1553407). **Author contributions:** R.L., Q.H., X.C. and M.B.M. design the study, R.L., Q.H. ,X.C. , J. L. and J. C. implement the experiment, R.L., Q.H. ,X.C., J.C. and M.B.M. conduct the analysis, R.L.,Q.H.,X.C and M.B.M. write the paper, M.B.M. and S.M. supervise the research. **Competing interests:** The authors declare no competing interests. **Data and materials availability:** A full description of the implementation of this work as well as additional results and other programs is available in the supplementary materials.

## Supplementary Materials:

Materials and Methods
Figures S1-S4
Tables S1-S2

# Supplemental Information

# Design of Hybrid Wind Turbine with Embedded Mechanical Storage Providing Dispatch Capability

# Materials and Methods

Detailed design, operation, scheduling, and cost analysis of the proposed hybrid wind turbine (HWT) are presented in this supplementary information. The detailed mechanical structures and operation mechanisms for critical sub-components of the HWT are elaborated first. For the hybrid wind turbine, optimal control strategies for storage and release of energy in the mechanical add-ons are described in the section 2. A novel unit commitment model to optimally dispatch the system with consideration of features for the hybrid wind turbine is presented in section 3. Section 4 summarizes the breakdown of the incremental costs for the proposed hybrid turbine design.

## S1. Detailed Mechanical Structures and Operation Mechanisms of VDM and CVT

The mechanical structure of the hybrid wind turbine was illustrated in Fig 1. The mechanical add-ons include continuously variable transmission (CVT), a variable displacement machine (VDM), a thermal energy storage (TES) system, and an air storage tank (AST). The air storage tank and thermal energy storage are similar to those in CAES systems (compressed air energy storage), with over 10 projects in operation or under construction [s12]. The critical structure converting kinetic energy from/to compressed air involves the VDM and CVT. Detailed structures and operational mechanisms are illustrated as follows.

The VDM is an axial multi-piston device employed to produce or consume compressed air by working as either a compressor or expander. It consists of a driveshaft, a wobble plate, multiple pistons and cylinders (Fig.S1). The wobble plate angle (denoted as $\delta$ ) is used to regulate the compression ($\delta > 0$) and expansion modes ($\delta < 0$) of the VDM. The piston and air movements of one single cylinder in the compression and expansion mode are illustrated in Fig.S1B and Fig.S1C, respectively. Each piston experiences a change of position sequentially from left to right in Fig.S1B while rotating along the VDM shaft. The compression process can be divided into three phases: the closed compression, the open injection, and the open suction. In the closed compression phase, the ambient air is compressed in the closed cylinder chamber, and its air pressure has to reach the pressure of the air storage unit (ASU) at the end of this phase. The compressed air is ejected then into the ASU interacting in the process with the TES system. After ejection, the valve sucks ambient air into the cylinder in the last phase of the operating cycle.

To maintain a high efficiency operation of the VDM with variable kinetic energy input/output, coordinated adjustments are required for the rotation speed of the VDM, wobble plate angle ($\delta$), and the neutral piston displacement (NPD, denoted as $H$). The rotation speed of the VDM is adjusted in the hybrid wind turbine by CVT, a technology widely applied with transmission systems in the auto industry. The detailed structure of the CVT is illustrated in Fig. S2. It is composed of a primary shaft driven by the rotor of the wind turbine, a secondary shaft connected to the generator, and a secondary shaft connected to the VDM (Fig.S2). The control parameters ($\delta$ , $H$), as indicated in Fig.S1A, can be determined by the boundary conditions for the VDM, such as the torque posed by the shaft and the pressure in the air tank. The detailed mathematical formulation determining the control parameters of $\delta$ and $H$ are available from the authors. With the coordination of CVT rotation speed control and the control pair ($\delta$ , $H$) of the VDM, the compression and expansion operation modes can realize a 75%-85% efficiency over the entire range of the operational status of the VDM.

## S2. Scheduling Models of the Hybrid Wind Turbine

With the mechanical add-ons to the hybrid wind turbine, to maximize the electricity yield it is important to optimally determine the internal energy exchange between rotor, generator and the added mechanical storage. It is important also in a market environment to do this to maximize the profit of the wind generators. In this section, the internal energy flow and the control model are described first, followed by the models employed to maximize the electricity yield and revenue for a market application.

1) *Internal power flow model of hybrid wind turbine*

The internal power flow of the HWT is illustrated in Fig.S3. The kinetic energy captured by the blades is used either to generate electricity directly or it is stored by driving the VDM. Electricity can be generated from either the kinetic energy supplied directly by the rotor or with energy stored via the VDM. The embedded mechanical add-ons can function as a kinetic energy buffer. The surplus kinetic energy stored in the TES and ASU can be released through discharge of the VDM if necessary at another time period. The modeling formulations below represent the internal power balance and relevant constraints for different subcomponents of the hybrid wind turbine.

The electric power output of the hybrid WT is formulated as:

$$P_t^{HWT} = P_t^{B,HWT} + P_t^{Vd} - P_t^{Vc}, \forall t \tag{1}$$

$$P_t^{B,HWT} \leq P_t^{B,Curve}, \forall t \tag{2}$$

$$P_t^{HWT} \leq P_{rated}^{WT}, \forall t \tag{3}$$

where $P_t^{HWT}$ represents the power output of the hybrid WT, $P_t^{B,HWT}$ is the kinetic energy captured by the blades of the turbine, $P_t^{Vc}$ is the compression power of the VDM, $P_t^{Vd}$ denotes the expansion power of VDM, $P_t^{B,Curve}$ is the maximum kinetic power defined by the power curve in Fig.1B, and $P_{rated}^{WT}$ is the rated electric power of the HWT. The term $P_t^{Vc} P_t^{Vd}$ should equal zero at any time, either in the compression mode ($P_t^{Vc} > 0, P_t^{Vd} = 0$) or in the expansion mode ($P_t^{Vd} > 0, P_t^{Vc} = 0$).

The kinetic energy stored in the embedded TES and ASU of the HWT is formulated as:

$$E_{t+1}^{str} = \left(1 - \gamma^{str}\right) E_t^{str} + \eta^{Vc} P_t^{Vc} \Delta t - \frac{P_t^{Vd} \Delta t}{\eta^{Vd}}, \forall t \tag{4}$$

$$E_{\min}^{str} \leq E_t^{str} \leq E_{\max}^{str}, \forall t \tag{5}$$

$$0 = P_{\min}^{Vc} \leq P_t^{Vc} \leq P_{\max}^{Vc} = P_{rated}^{VDM}, \forall t \tag{6}$$

$$0 = P_{\min}^{Vd} \leq P_t^{Vd} \leq P_{\max}^{Vd} = \eta^{Vd} P_{rated}^{VDM}, \forall t \tag{7}$$

where $E_t^{str}$ represents the mechanical energy stored at *t*, $\gamma^{str}$ represents the coefficient for self-discharge, $\eta^{Vc}$ denotes the compression efficiency of the VDM, $\eta^{Vd}$ is the expansion efficiency, $\Delta t$ is the time interval between two consecutive time periods, $E_{\min}^{str}$ and $E_{\max}^{str}$ are the minimum and maximum volume of mechanical energy stored, $P_{\min}^{Vc}$ and $P_{\max}^{Vc}$ are the lower and upper bound of the VDM charging power, $P_{\min}^{Vd}$ and $P_{\max}^{Vd}$ are the lower and upper bounds of the VDM discharging power, and $P_{rated}^{VDM}$ is the rated power capacity of the VDM. It should be noted that $P_{\max}^{Vd}$ and $P_{\max}^{Vc}$ are not necessarily equal as indicated in Equations (6) and (7).

### 2) *Electricity generation maximization model*

With the detailed description of the internal power exchange of the hybrid wind turbine and the corresponding limitations, we can maximize the total electricity yield with changing wind speeds employing the mathematical formulation as follows:

$$
\begin{gathered}
\text{Max } \frac{1}{8760 \times P_{rated}^{WT}} \sum_{t=1}^{8760} P_t^{HWT} \Delta t \\
subject\ to \ \text{ internal power flow constraints for HWT defined in } (1) - (7)
\end{gathered}
\tag{8}
$$

### 3) *Optimal scheduling model to maximize the revenue in wholesale markets*

In a power market environment, revenue from a wholesale electricity market depends not only on the total electricity generated, but also on the price when wind power is delivered to the market. Further considering the change of market clearing price in addition to the changing wind speed, the model to maximize the profit of proposed hybrid wind turbine in electricity market is summarized as follows:

$$
\begin{gathered}
\text{Max } \sum_{t=1}^{8760} \lambda_t^E P_t^{HWT} \Delta t \\
subject\ to \ \text{ internal power flow constraints of HWT defined in } (1) - (7)
\end{gathered}
\tag{9}
$$

where $\lambda_t^E$ denotes the electricity market price in the market region. Wholesale electricity market prices can change significantly over different regions. For all six US power markets investigated in the main text, we selected one reference nodal price as representative for each market. The detailed reference nodal price selection method is documented in xx. This reference node includes *NIPS.MICHCP12* for the PJM market, *LONG-LAKE-PHOENIX* for the NYISO market,

NEISO-LBMP-Reference for the ISO-NE market, ALTW.OTTUMW1 for the MISO market, HB-HOUSTON for the ERCOT market, and 0096WD_7_N001 for the CAISO market.

## S3. Unit Commitment Model for Optimally Operation of Power Systems Incorporating HWT

With the embedded storage capabilities, the hybrid wind turbine can provide critical flexibility for system operation. For optimally dispatching the system in the presence of the proposed hybrid wind turbine, a novel unit commitment model is developed here, taking into account regular thermal power plants, combined heat and power (CHP) units, conventional wind farms as well as proposed hybrid wind turbines. The objective function is designed to minimize the system operation cost (fuel cost and start-up cost) as follows:

$$\min \quad f = \sum_{t=1}^{N_T} \sum_{i=1}^{N_c} C_{i,t}^{p} + \sum_{t=1}^{N_T} \sum_{i=1}^{N_c} C_{i,t}^{c} + \sum_{t=1}^{N_T-1} \sum_{i=1}^{N_c} S_{i,t}^{c} + \sum_{t=1}^{N_T-1} \sum_{i=1}^{N_p} S_{i,t}^{p} \tag{10}$$

where $N_T$ represents the number of time periods, $N_p$ and $N_c$ denote the number of conventional thermal power plants and CHPs, respectively. $C_{i,t}^{c}$ and $S_{i,t}^{c}$ are the fuel cost and start-up cost for CHPs. The fuel costs for power plants $C_{i,t}^{p}$ depend linearly on fuel consumption. $S_{i,t}^{p}$ represents the start-up cost for conventional power plants.

Constraints of the conventional unit commitment model involve power balance, system reserve requirements, flexibility requirements for conventional thermal and CHP units. The full set of equation for the unit commitment problem can be found in Ref S1. With addition of the hybrid wind turbine, we need to reformulate several critical constraints. The system power balance constraint is formulated as:

$$\sum_{i=1}^{N_p} p_{i,t}^{e} + \sum_{i=1}^{N_c} p_{i,t}^{c} + \sum_{i=1}^{N_w} p_{i,t}^{HWT} + \sum_{i=1}^{N_b} p_{i,t}^{b} = P_t, \forall t \tag{11}$$

where $P_t$ is the system power demand at time $t$, $p_{i,t}^{b}$ is the power imported from $i^{\text{th}}$ neighboring regions at time $t$, $N_w$ is the number of hybrid wind turbines in the investigated power system.

The system reserve constraint is formulated as:

$$\sum_{i=1}^{N_p} u_{i,t}^{e} \overline{p}_{i}^{e} + \sum_{i=1}^{N_c} \widehat{p}_{it}^{c} + \sum_{i=1}^{N_b} p_{i,t}^{b} \geq P_t + R_t^{S} - \sum_{i=1}^{N_w} R_{i,t}^{W}, \forall t \tag{12}$$

where $u_{i,t}^{e}$ is the binary variable including the on/off status of thermal plant $i$ at time $t$, $\overline{p}_{i}^{e}$ is the nameplate capacity for the $i^{\text{th}}$ thermal unit, $\widehat{p}_{i,t}^{c}$ indicates the maximum possible power output for the $i^{th}$ CHP unit at time $t$, $R_t^{S}$ is the required system reserve margin at time $t$, $R_{i,t}^{W}$ is the reserve contribution from the hybrid wind turbine at time $t$. As indicated in Fig.S3, the reserve capacity of the hybrid WT, $R_{i,t}^{W}$, can be derived from two sources: under-utilized power could be captured by the blades, $P_t^{sr,1}$, and the potential discharging capacity of the VDM, $P_t^{sr,2}$. These two power reserve capacities are limited by the operation status of the hybrid WT, and can be formulated as:

$$R_t^{W} = P_t^{sr,1} + P_t^{sr,2}, \forall t \tag{13}$$

$$0 \leq P_t^{HWT} + R_t^{W} \leq P_{rated}^{WT}, \forall t \tag{14}$$

$$0 \leq P_t^{sr,1} \leq P_t^{B,Curve} - P_t^{B,HWT}, \forall t \tag{15}$$

$$0 \leq P_t^{sr,2} \leq [(1 - \gamma^{str})E_t^{str} - E_{\min}^{str}]\eta^{Vd}/\Delta t - P_t^{Vd}, \forall t \tag{16}$$

The modified unit commitment model is employed to simulate the West Inner Mongolia power systems with an hourly time resolution over an entire year. The simulation is conducted on Harvard Odyssey Server, with the solver of Gurobi 8.0.1. Detailed data and mathematical formulations are available from the authors.

# S4. Capital Cost Breakdown of Hybrid Wind Turbine

This section evaluates the cost increase required for the hybrid wind turbine as compared with the traditional turbine. For the conventional turbine, the total investment cost and detailed breakdowns are based on NREL statistics from Ref S2 and Ref S3. According to the wind energy review of NREL in 2017 (See Ref S2), the per kW capital cost of the wind turbine is $1,610, and a standard 2.5MW wind turbine costs $4,025. Based on the capital cost breakdown of wind turbine released by NREL (See Ref S3), we summarized each term of the conventional 2.5MW wind turbine in Table S2. The cost increment for the hybrid wind turbine is detailed as follows.

The hybrid wind turbine allows for capturing additional kinetic energy when the wind speed is higher than the rated speed, which leads to an increase in both the rotation speed and the torque imposed on the shaft. Comparing a 2.5 MW hybrid WT to a conventional WT at the same rated capacity, the hybrid WT increases the maximum shaft torque by 66.86% (Fig.S4). Generally, wind blades are designed to survive under 70m/s wind conditions (See Ref S4) for conventional turbines. Thus, the increase in the rotation speed does not pose a threat to the wind blade of the proposed hybrid WT, and the blade cost stays unchanged. Nevertheless, the change of shaft torque does increase the requirement on the low-speed shaft, and shear stress is inversely proportional to the cube of shaft diameter (See Ref S5). To satisfy the increased shaft torque and the shear stress, the low-speed shaft diameter needs to be increased by18.61% ($\sqrt[3]{(1 + 0.6686)} - 1$). Since the material cost of the shaft is proportional to the square of the shaft diameter, the cost of the low-speed shaft is increased by 40.68%, as illustrated in Table S2.

A similar design of VDM has been adopted by A/C system of modern automobile. In an automobile, the A/C system uses around 4 horsepower (3 kW) of the engine's power, thus increasing the fuel consumption of the vehicle (See Ref S6). The cost for a vehicle variable speed compressor for air conditioning is $180-$220 (See Ref S7). Thus, the per kW cost of VDM is estimated here at $60-$73, and a 3.33MW VDM machine would cost $198,000-$240,000, as indicated in Table S2.

The CVT is widely applied also in the automobile industry. Take Nissan as an example. It is equipped with the CVT transmission, and the replacement cost is $4000-$7000 for a 200 horsepower engine (See Ref S8, Ref S9), equivalent to $26.67-46.67 per kW. Thus, for the 3.33MW VDM application for the 2.5MW hybrid wind turbine considered here, the cost of CVT is estimated at around $88,000-$154,000, as indicated in Table S2. It is noted that the CVT currently used in the passenger cars is much more complex than the structure required in the hybrid wind turbine, as the CVT design in the passenger cars has to ensure smoothness for switching and must be lightweight. The cost assumed here is expected thus to lie on the conservative end of the analysis.

TES and ASU are the mechanical energy storage units for the proposed hybrid WT. One portion of the collected 1kWh kinetic energy is stored in the TES in the form of air-compression heat, and another portion is collected in the ASU as air-potential energy. The cost of the packed-bed TES storage with concrete utilized for the proposed hybrid WT is $1.46/kWh (See Ref S10), and the cost of the underground storage chamber is $2/kWh (See Ref S11). Assuming that the kinetic energy is equally distributed as air-compression heat and air-potential energy, the averaged TES and ASU cost for the storage units is $2.23/kWh. For a 2.5MW hybrid WT with 12h storage capacity and 75% VDM efficiency, the storage costs $88,308. It should be noted that, for the current settings, the storage capacities of TES and ASU are oversized. The ASU and TES costs can be decreased with an optimal sizing approach for potential sites targeted for installation of the proposed hybrid WTs.

In summary, compared to a traditional WT with the same power capacity, the capital cost of the proposed hybrid WT is increased by 9.42%~12.67%.

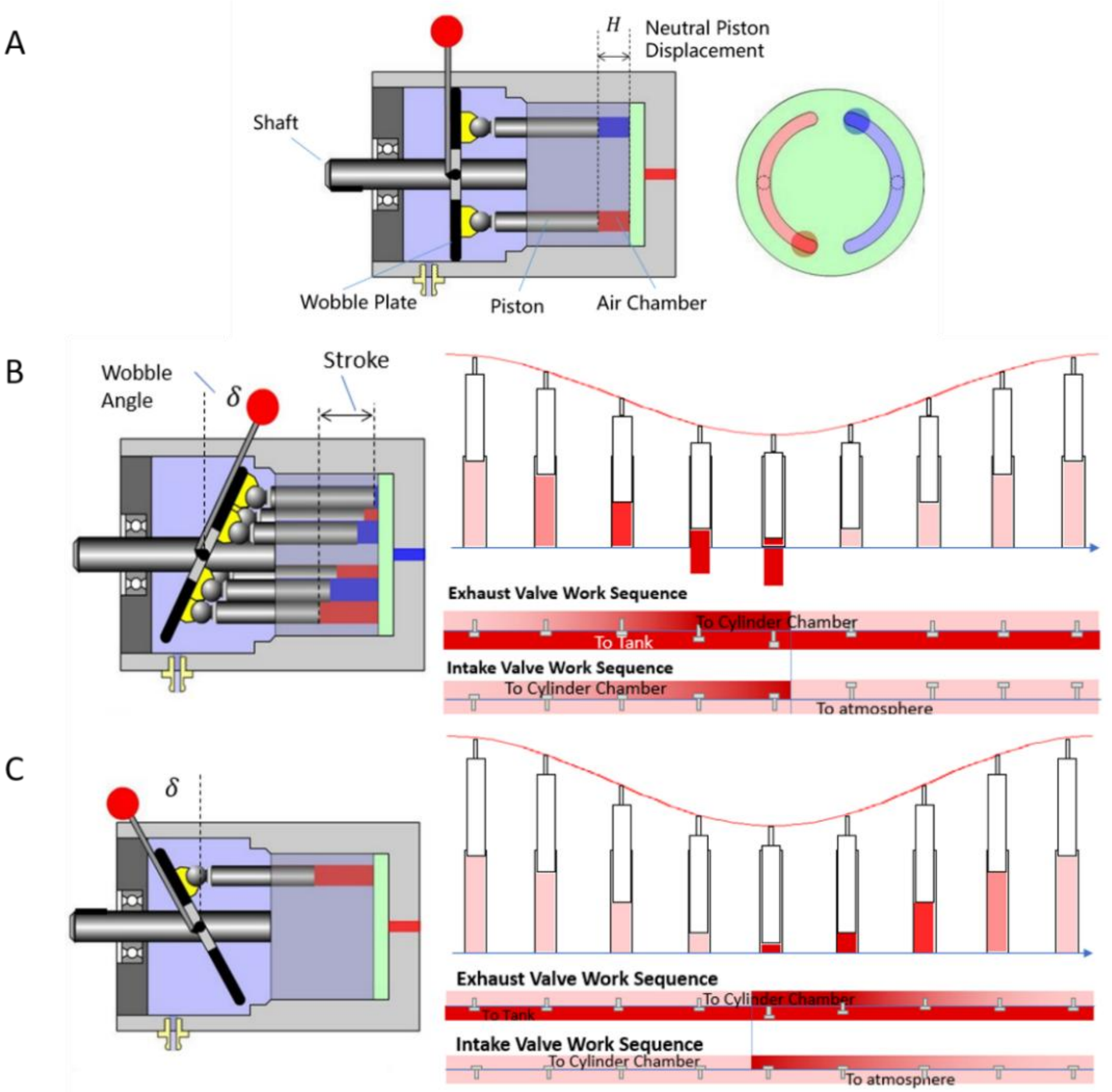

**Figure S1:Mechanical structure and operation modes of the VDM.** (A) The mechanical structure of the VDM. VDM is a reversible machine composed of a shaft, wobble plate, multiple pistons, and air chamber. (B) Compression mode of the VDM. VDM works as a compressor to store the wind kinetic energy by producing compressed air at higher wind speeds. (C) Expansion mode of the VDM. VDM works as an expander to provide wind kinetic energy by consuming compressed air at lower wind speeds.

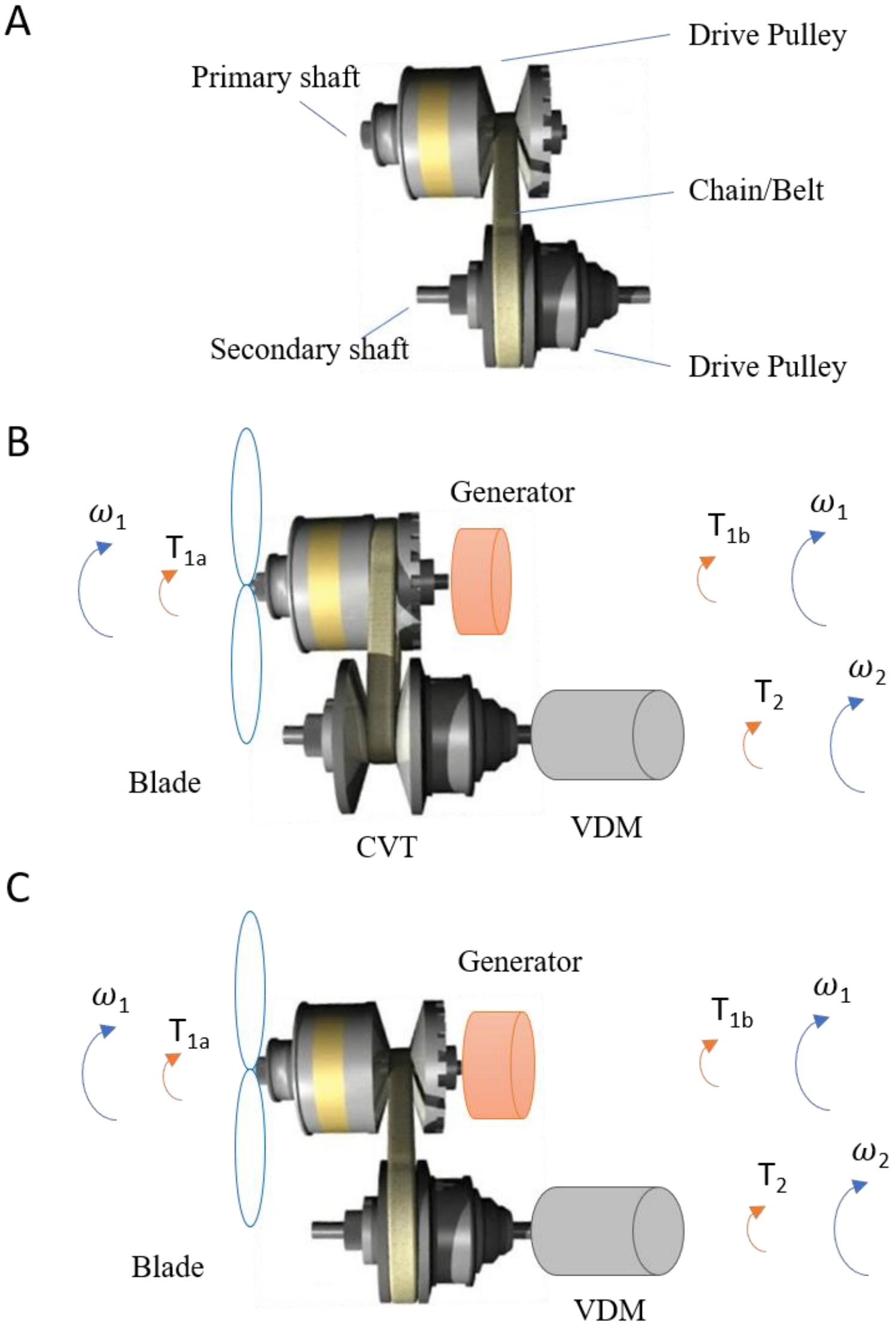

**Figure S2:Mechanical Structure and operation status of CVT.** (A) The mechanical structure of CVT. (B) Increasing gear state of CVT. (C) Reduction gear state of CVT.

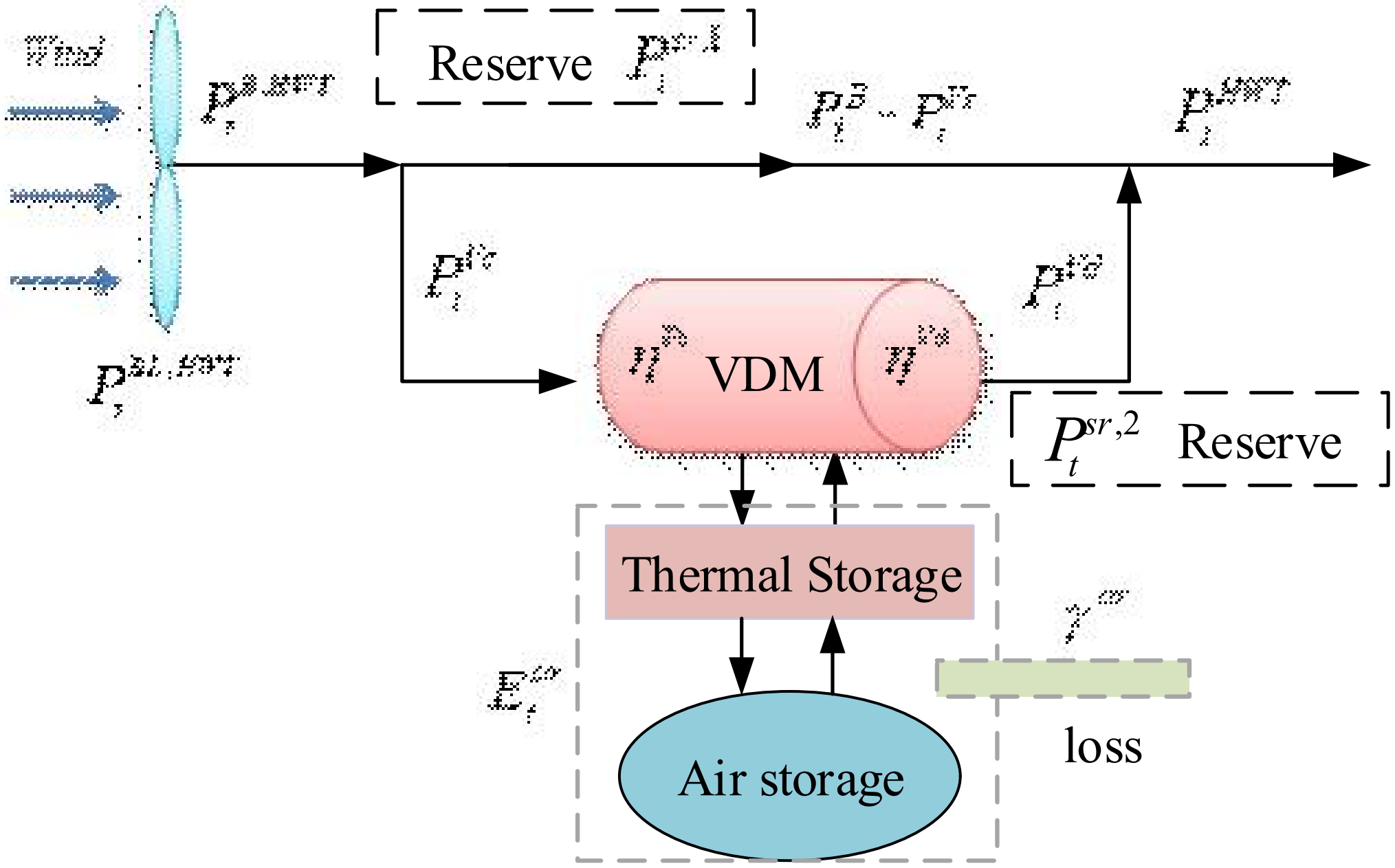

**Figure S3:Internal power flow of the hybrid WT.**

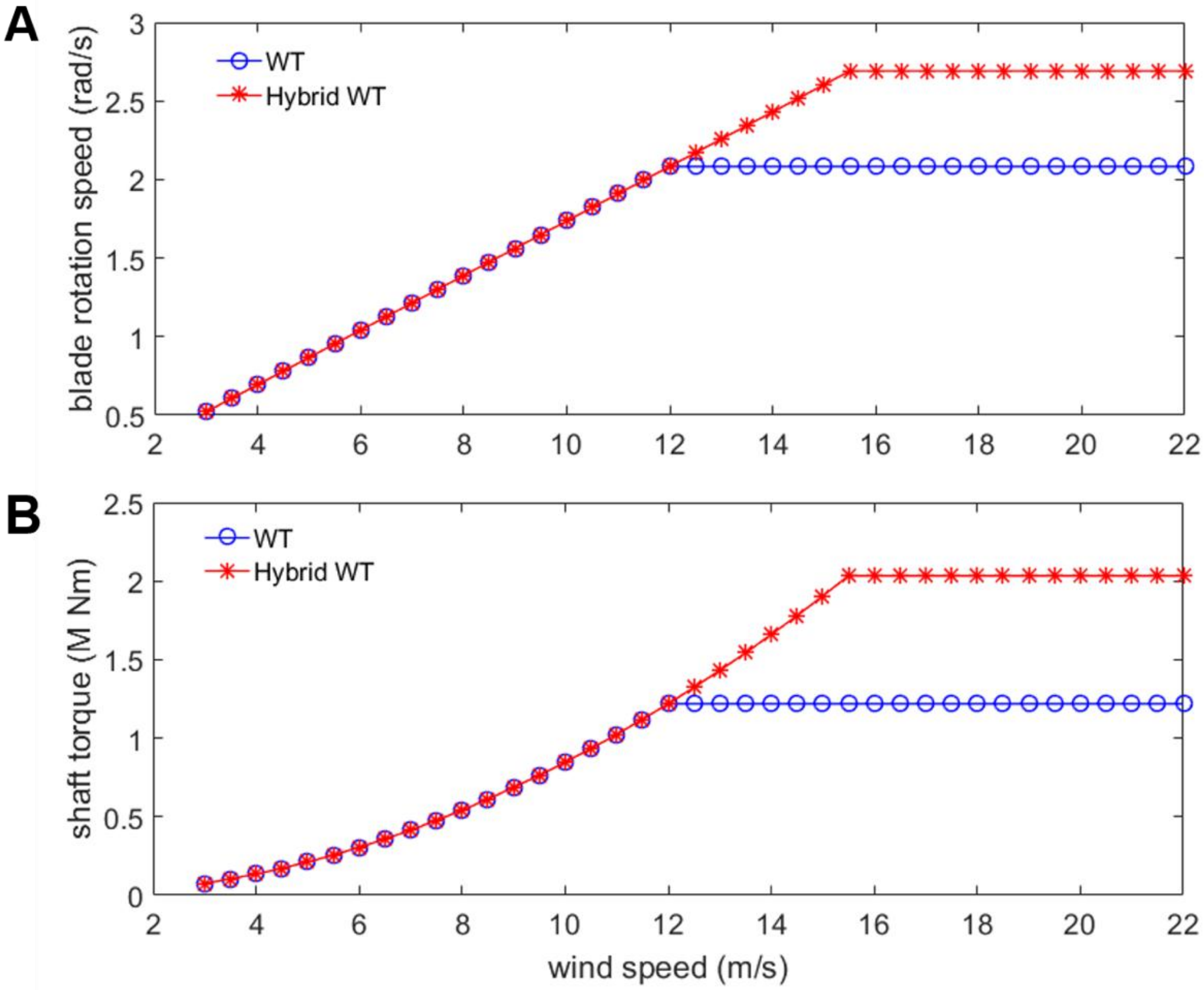

**Figure S4:Blade rotation speed and shaft torque of traditional WT and the proposed hybrid WT with 2.5MW rated power.** (A) Rotation speed comparison of WT and hybrid WT. (B) Shaft torque comparison of WT and hybrid WT.

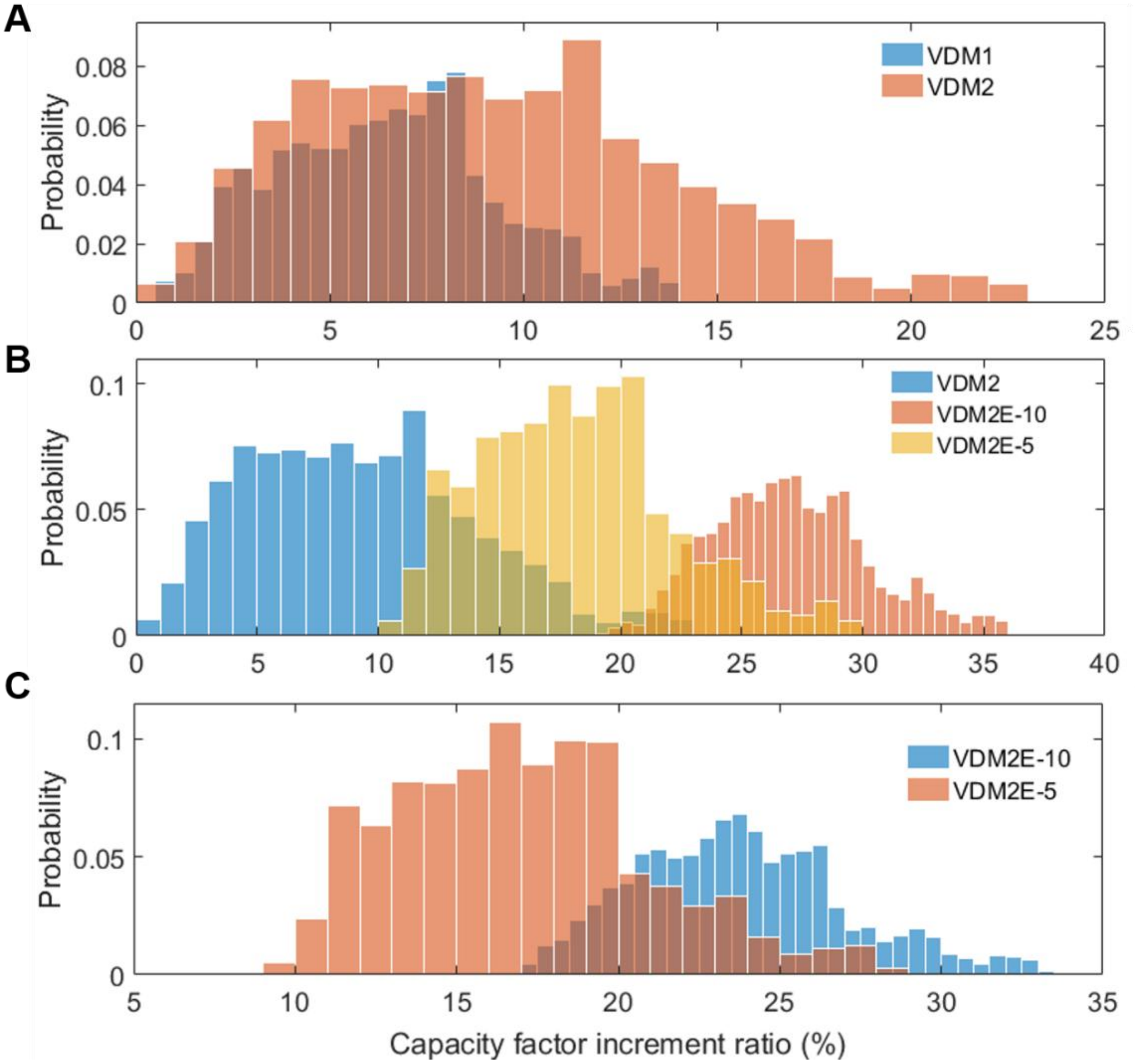

**Figure S5:Sensitivity analysis of the wind electricity generation capability of the hybrid wind turbine.** (A) Capacity factor increment of hybrid WT with respect to WT regarding the power capacity of VDM. The 1.5MW hybrid WT, equipped with mechanical storage of a 2MW VDM, outperforms 1MW VDM. (B) Capacity factor increment of hybrid WT with respect to WT regarding different blade radius for a 2 MW VDM capacity. With a 5% blade radius increment, the CF increment can reach 10%-30%, and with a 10% blade radius increment, the CF increment is in the range 20%-37%. (C) Capacity factor increment of the hybrid WT with respect to a WT with the same blade length increment. With 5% radius increment, the CF increment is in the range 9%-28%, and with 10% radius increment, the CF increment reaches 17.5%-34%.

**Table S1.**

**Parameter settings for the 1.5MW and 2.5 MW hybrid WT and WT.** The parameters are based on the typical parameters of GoldWind 1.5 MW WT and GE 2.5 MW WT, respectively.

**(A)** 1.5MW GoldWind WT and 1.5MW hybrid WT

| Parameter | Value | Unit | Parameter | Value | Unit |
|---|---|---|---|---|---|
| cut-in speed | 3.0 | m/s | $P_{rated}^{VDM}$ | 2 | MW |
| rated speed | 11.0 | m/s | $E_{\max}^{str}$ | $24\ P_{rated}^{VDM}$ | MWh |
| cut-out speed | 22.0 | m/s | $E_{\min}^{str}$ | $0.1E_{\max}^{str}$ | MWh |
| $R^{WT}$ | 38.5 | m | $\eta^{Vc}$ | 0.80 | —— |
| $P_{rated}^{WT}$ | 1.5 | MW | $\eta^{Vd}$ | 0.80 | —— |

**(B)** 2.5MW General Electric WT and 2.5MW hybrid WT

| Parameter | Value | Unit | Parameter | Value | Unit |
|---|---|---|---|---|---|
| cut-in speed | 3.0 | m/s | $P_{rated}^{VDM}$ | 3.33 | MW |
| rated-speed | 12.0 | m/s | $E_{\max}^{str}$ | $24P_{rated}^{VDM}$ | MWh |
| cut-out speed | 25 | m/s | $E_{\min}^{str}$ | $0.1E_{\max}^{str}$ | MWh |
| $R^{WT}$ | 50 | m | $\eta^{Vc}$ | 0.80 | —— |
| $P_{rated}^{WT}$ | 2.5 | MW | $\eta^{Vd}$ | 0.80 | —— |

**Table S2.**
**Capital cost break-down of the 2.5 MW hybrid WT and 2.5 MW WT.**

| Component | WT | Hybrid WT (Optimistic) | | Hybrid WT (Pessmistic) | |
|---|---|---|---|---|---|
| | **Cost (K$)** | **Costs (K$)** | **Increment** | **Costs (K$)** | **Increment** |
| **Rotor** | **932** | **932** | | **932** | |
| Blades | 644 | 644 | 0.00% | 644 | 0.00% |
| Hub | 121 | 121 | | 121 | |
| Pitch mchnsm & bearings | 156 | 156 | | 156 | |
| Spinner, Nose Cone | 11 | 11 | | 11 | |
| **Drive train,nacelle** | **1327** | **1618** | | **1727** | |
| Low speed shaft | 10 | 14 | **40.68%** | 14 | **40.68%** |
| Bearings | 65 | 65 | | 65 | |
| Gearbox/ **(Gearbox+CVT)** | 290 | 379 | **30.66%** | 446 | **53.59%** |
| Mech brake, HS cpling etc | 8 | 8 | | 8 | |
| Generator/**(Generator+VDM)** | 215 | 413 | **92.09%** | 455 | **111.63%** |
| Variable spd eletronics | 311 | 311 | | 311 | |
| Yaw drive & bearing | 89 | 89 | | 89 | |
| Main frame | 83 | 83 | | 83 | |
| Electrical connections | 157 | 157 | | 157 | |
| Hydraulic, Cooling system | 47 | 47 | | 47 | |
| Nacelle cover | 52 | 52 | | 52 | |
| **Control, Safety System, Monitoring** | **55** | **55** | | **55** | |
| **Tower** | **658** | **658** | | **658** | |
| **Storage (TES+ASU)** | **0** | **88** | | **88** | |
| **Balance of Station Cost** | **1053** | **1053** | | **1075** | |
| Foundations | 110 | 110 | | 110 | |
| Transportation | 234 | 234 | | 234 | |
| Roads, Civil Work | 184 | 184 | | 184 | |
| Assembly & Installation | 135 | 135 | | 135 | |
| Electrical Interface/Connections | 300 | 300 | | 300 | |
| Engineering & Permits | 90 | 90 | | 90 | |
| **Initial Capital Cost** | **4025** | **4404** | **9.42%** | **4535** | **12.67%** |

[S1] Chen, X., McElroy, M.B., and Kang, C. (2017). Integrated energy systems for higher wind penetration in China: formulation, implementation, and impacts. IEEE Transactions on Power Systems *33(2)*, 1309-1319.

[S2] Stehly, T.J., Beiter, P.C., Heimiller, D.M., and Scott, G.N. (2018). 2017 Cost of Wind Energy Review (No. NREL/TP-6A20-72167). National Renewable Energy Lab.(NREL), Golden, CO (United States). https://www.nrel.gov/docs/fy18osti/72167.pdf

[S3] Fingersh, L., Hand, M., and Laxson, A. (2006). Wind Turbine Design Cost and Scaling Model. National Renewable EnergyTechnical Report NREL/TP-500-40566. Lab(NREL), Golden, CO (United States). https://www.nrel.gov/docs/fy07osti/40566.pdf

[S4] Jonkman, J., Butterfield, S., Musial, W., and Scott, G. (2009). Definition of a 5-MW reference wind turbine for offshore system development (No. NREL/TP-500-38060). National Renewable Energy Lab(NREL), Golden, CO (United States).

[S5] Design of Shaft. https://uni.edu/~rao/Md-17%20Shaft%20Design.pdf

[S6] https://en.wikipedia.org/wiki/Automobile_air_conditioning

[S7]https://www.buyautoparts.com/howto/how-much-does-a-ac-compressor-cost.htm

[S8]https://www.baautocare.com/car-repair-education-and-info-blog/bid/79712/Should-I-Own-a-Car-with-a-Continuously-Variable-Transmission

[S9]https://www.powertrainproducts.net/ProductDetails.asp?ProductCode=NISSAN-CVT&utm_source=google-ads&utm_medium=s-shopping&utm_source=google&utm_medium=cpc&gclid=CjwKCAjw_YPnBRBREiwAIP6TJ_dhbpQmXqRZ220NRoPT49PA8B9E9JTLQzt3XHltF6mQ6BshuKK08hoCzooQAvD_BwE

[S10] Strasser, M.N., and Selvam, R.P. (2014). A cost and performance comparison of the packed bed and structured thermocline thermal energy storage systems. Solar Energy *108*, 390-402.

[S11] Liu, J., Zhang, X., Xu, Y., Chen, Z., Chen, H., and Tan, C. (2014). Economic analysis of using above ground gas storage devices for compressed air energy storage system. Journal of Thermal Science *23(6)*, 535-543.

[S12] Budt M, Wolf D, Span R, et al. (2016). A review on compressed air energy storage: Basic principles, past milestones and recent developments. Applied Energy *170*, 250-268.